\documentclass[a4paper,11pt]{article}
\usepackage{pos}

\title{Revealing the Cronin effect through Drell-Yan in $p$-$A$ collisions}
\ShortTitle{Revealing the Cronin effect through Drell-Yan in $p$-$A$}

\author[a]{R.~Datta}
\author[a]{R.~Dolan}
\author[a]{E.~Kolbusz}
\author[b]{I.~Soudi}
\author[c,d,e]{C.~Sirimanna}
\author*[a]{A.~Majumder}
\author[a]{S.~A.~Jahan}
\author[a]{S.~F.~M.~Mehdi}
\author[a]{J.~A.~Raj}

\affiliation[a]{Department of Physics and Astronomy, Wayne State University,\\
  666 W. Hancock St., Detroit, MI 48201, USA}
\affiliation[b]{Fakult\"at f\"ur Physik, Universit\"at Bielefeld,\\
  D-33615 Bielefeld, Germany}
\affiliation[c]{Department of Physics, Duke University,\\
  Durham, NC 27708, USA}
\affiliation[d]{Cyclotron Institute, Texas A\&M University,\\
  College Station, TX 77843, USA}
\affiliation[e]{Department of Physics and Astronomy, Texas A\&M University,\\
  College Station, TX 77843, USA}

\emailAdd{majumder@wayne.edu}

\abstract{Measurements of Drell-Yan dilepton production in $p$-$A$ collisions, from fixed-target
experiments at Fermilab to PHENIX at RHIC, show that the $A$-scaled ratio of the transverse
momentum ($q_\perp$) spectrum in $p$-$A$ to that in $p$-$p$ rises from below unity at small
$q_\perp$ to above unity at $q_\perp \sim 2$--$4$~GeV, often with a bump-like structure. We
calculate Drell-Yan production at large transverse momentum, $\Lambda_{\rm QCD} \ll q_\perp
\sim Q$, at next-to-leading order (NLO) and nuclear-enhanced next-to-leading twist (NLT), in
which a hard parton from the proton scatters softly off a gluon or a quark in one nucleon of the
nucleus before the hard process in another. Requiring both a length enhancement $\propto
A^{1/3}$ and the smallest possible momentum fraction of the soft parton isolates 24 leading
central-cut diagrams, half of which involve soft quark scattering that converts the flavor of the
hard parton. All leading terms factorize into products of three forward transverse momentum
dependent parton distributions. With Gaussian transverse momentum distributions, the
calculation reproduces the bump in the ratio measured by PHENIX in $p$+Au collisions at
$\sqrt{s_{NN}} = 200$~GeV. 
}

\FullConference{13th International Conference on Hard and Electromagnetic Probes of High-Energy Nuclear Collisions (HardProbes2026)\\
21-26 June 2026\\
Nashville, Tennessee, USA\\}

\begin{document}
\maketitle

\section{Introduction}

The initial-state transverse momentum of partons in nuclei is thought to cause several
features of $p$-$A$ collisions, from Cronin enhancement of hadron spectra~\cite{Cronin:1974zm}
to, possibly, the azimuthal anisotropy at high transverse momentum~\cite{Soudi:2023epi,Soudi:2024slz}.
Drell-Yan (DY) production~\cite{Drell:1970wh} offers an independent handle, free of final-state effects, since the
dilepton pair does not interact strongly.
Over a period of 30 years, experiments from Fermilab to RHIC~\cite{NA10:1987hho,Alde:1990im,NuSea:1999egr,PHENIX:2018dwt}
have found that the $A$-scaled ratio $R_{pA}$ of the DY $q_\perp$ spectrum in $p$-$A$ to that
in $p$-$p$ is below unity at small $q_\perp$ and rises above unity at $q_\perp \sim
2$--$4$~GeV, with or without a bump. In the recent PHENIX $p$+Au data~\cite{PHENIX:2018dwt},
this enhancement is seen mostly in the $p$-going direction. The structure appears for dilepton
masses between the $J/\psi$ and the $\Upsilon$ resonances, $4.8~{\rm GeV} \lesssim Q \lesssim 8.2$~GeV,
where perturbation theory should hold.

Nuclear effects in DY have been studied at NLT in the collinear (gradient) expansion~\cite{Guo:1997it,Fries:1999jj,Fries:2000da,Xing:2011fb}, in the color dipole
approach~\cite{Johnson:2006wi}, and with TMD evolution in soft-collinear effective
theory~\cite{Ke:2024emw}, which assumes $q_\perp \ll Q$ and does not describe the jump (or bump) in the
PHENIX data. Here we calculate the nuclear-enhanced NLT corrections in the hard region
$\Lambda_{\rm QCD} \ll q_\perp \sim Q$, where a hard parton from the proton undergoes a soft
pre-scattering in the nucleus before the hard process. The full calculation, including the
complete set of diagrams and a matching to resummed TMD distributions at small $q_\perp$, is
presented in Ref.~\cite{Datta:2026dqr}.

\section{Pre-scattering at leading order and next-to-leading twist}

We work in a frame where the nucleus moves in the $(+)$-direction with momentum
$P_A^+ = A p_A^+$, and the proton in the $(-)$-direction with momentum $p_B^-$. The hard
partons carry $p_1^+ = x_A p_A^+$ and $p_2^- = x_B p_B^-$. Soft exchanges with the nucleus
carry momentum $k$, with $k^- \ll k^+ \ll k_\perp \sim \Lambda_{\rm QCD}$. We assume that TMD
factorization~\cite{Collins:1984kg,Collins:2011zzd} extends to next-to-leading
twist~\cite{Qiu:1990xxa,Qiu:1990xy}, and we use the simplest factorized form of the TMD
distributions,
\begin{equation}
  f(x, k_\perp, Q^2) \simeq f(x, Q^2)\, \frac{e^{-k_\perp^2/\sigma}}{\pi\sigma} ,
  \label{eq:gauss}
\end{equation}
with collinear distributions from CT14 NLO~\cite{Dulat:2015mca} and, for the nucleus, EPPS16
shadowing~\cite{Eskola:2016oht} (collinear only).

\begin{figure}[b]
  \vspace{-10pt}
  \centering
  \includegraphics[width=0.338\textwidth,height=0.241\textwidth]{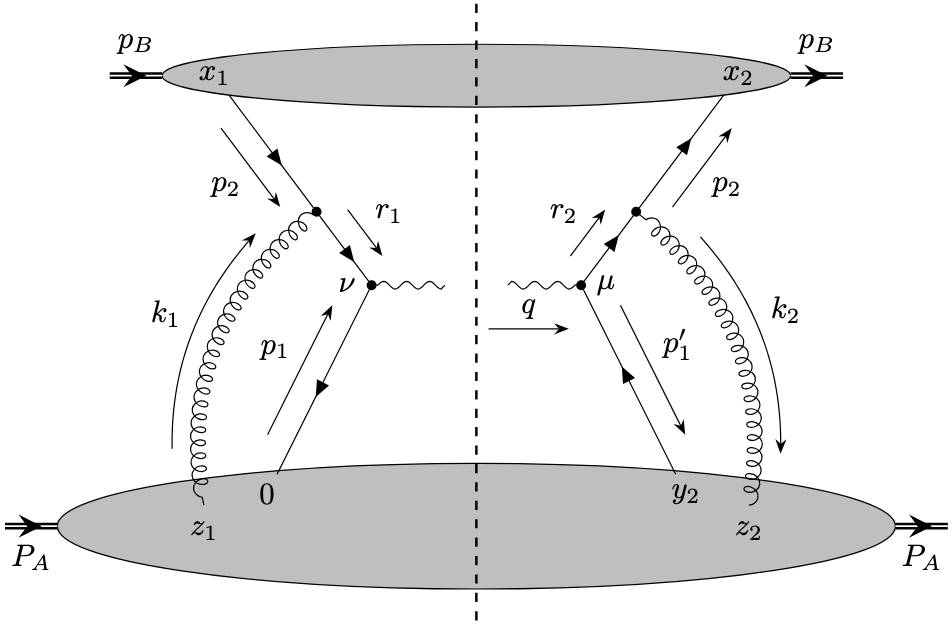}\hspace{0.04\textwidth}
  \includegraphics[width=0.362\textwidth,height=0.256\textwidth]{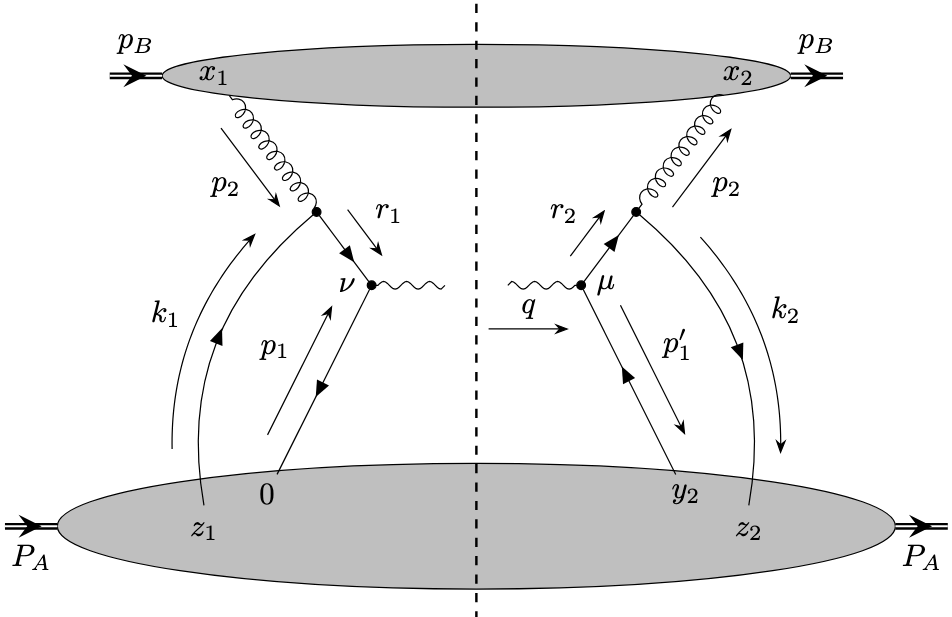}
  \caption{LO Drell-Yan at NLT. Left: the quark from the proton scatters off soft gluons from one
  nucleon ($z_1$, $z_2$) before annihilating with an anti-quark from another ($0$, $y_2$). Right: a
  hard gluon from the proton scatters off a soft quark and turns into the annihilating quark.}
  \label{fig:lo-nlt}
\end{figure}

The simplest NLT process is shown in the left panel of Fig.~\ref{fig:lo-nlt}. In $A^-=0$ gauge,
the nuclear matrix element is decomposed into a product of two nucleon states, one producing the
hard anti-quark and the other the soft gluons. Contour integrations over $k_1^+$ and $k_2^+$ put
the propagator before the hard vertex on shell and place both soft gluons on the same side of the
hard vertex. The integration over their mean light-cone position then yields a length
enhancement $R^- \propto A^{1/3}$. Assuming transverse translation invariance within a nucleon
removes all off-forward (generalized) distributions, and the result is a product of three forward
TMD distributions~\cite{Datta:2026dqr},
\begin{align}
  |\mathcal{M}|^2 = \int &dx_A dx_B d^2p_{1\perp} d^2p_{2\perp} d^2k_\perp (2\pi)^4
  \delta\Big(x_A + x_k - \tfrac{q^+}{p_A^+}\Big)\, \delta\Big(x_B - \tfrac{q^-}{p_B^-}\Big)\,
  \delta^2(\vec{p}_{1\perp} + \vec{p}_{2\perp} + \vec{k}_\perp - \vec{q}_\perp) \nonumber\\
  &\times \frac{128\pi^2\alpha_{EM}^2 f_q^2}{3Q^2 N_C}\,
  f_A(x_A, p_{1\perp}) f_B(x_B, p_{2\perp})
  \left[ C(p_\alpha, p_\beta)\, G_A(x_k, k_\perp)\, \frac{16\pi^2 \alpha_S R^-}{4 N_C\, p_2^-} \right] .
  \label{eq:lo-nlt}
\end{align}
The square bracket is the additional factor relative to leading
twist. Without nucleon-nucleon correlations, $C = A\rho_N/(2p_A^+)$ contains the nuclear
density~\cite{Majumder:2007hx}. The factor $1/p_2^-$ is a power suppression, but it is offset by
the length $R^-$ and by the soft gluon distribution, evaluated at a very small momentum fraction,
$x_k = k_\perp^2/(2 p_2^- p_A^+) \sim 10^{-4}$--$10^{-3}$ at RHIC energies, where $G_A(x_k)$ is large.

The same steps applied to the right panel of Fig.~\ref{fig:lo-nlt} give a new contribution in
which the hard gluon from the proton scatters off a soft sea quark and turns into a hard quark.
In Eq.~\eqref{eq:lo-nlt}, $f_B \to G_B$, $G_A \to f_A$, and the bracket becomes
$C f_A(x_k, k_\perp)\, 8\pi^2\alpha_S R^-/(4 N_C\, x_B p_B^-)$. This flavor-changing contribution has no leading twist analogue and, as the summed small-$x$ sea is
about half the gluon distribution~\cite{H1:2009pze}, it is not suppressed.

With the Gaussians of Eq.~\eqref{eq:gauss}, the LT term has a $q_\perp$ width of $2\sigma$
(from $\vec{p}_{1\perp} + \vec{p}_{2\perp}$), while the NLT terms, with an extra $\vec{k}_\perp$,
have a width of $3\sigma$:
\begin{equation}
  \frac{d\sigma^{\rm LT}}{dQ^2 d^2q_\perp} = C_1(Q^2)\, \frac{e^{-q_\perp^2/(2\sigma)}}{2\pi\sigma}, \qquad
  \frac{d\sigma^{\rm NLT}}{dQ^2 d^2q_\perp} = C_2(Q^2)\, \frac{e^{-q_\perp^2/(3\sigma)}}{3\pi\sigma} .
  \label{eq:widths}
\end{equation}
Diagrams with both soft scatterings in the amplitude (or both in the complex conjugate)
contribute negatively at $k_\perp = 0$ and restore unitarity, which we implement with normalized
Gaussians. As the NLT distribution is wider, $R_{pA}$ rises with $q_\perp$ already at LO.

\section{Next-to-leading order at next-to-leading twist}

\begin{figure}[t]
  \centering
  \includegraphics[width=0.74\textwidth]{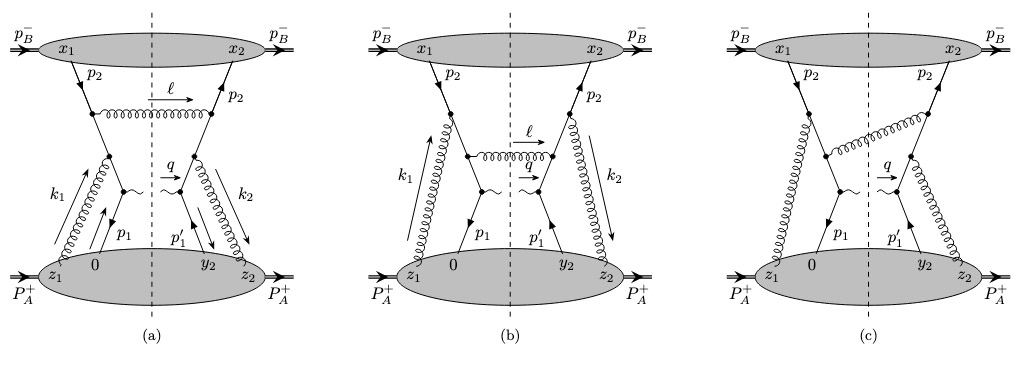}
  \caption{Three of the 16 central-cut NLO annihilation diagrams with soft gluon scattering at
  next-to-leading twist. Only diagram (b), where the soft scattering is completed before the hard
  process, is leading at $q_\perp \sim Q$.}
  \label{fig:nlo-nlt}
\end{figure}

At $q_\perp \sim Q$, the spectrum is dominated by NLO annihilation and Compton processes, where
the dilepton recoils against a hard parton with $\vec{\ell}_\perp \simeq
-\vec{q}_\perp$~\cite{Field:1989uq,Ellis:1981hk}. At NLT, soft scatterings can attach to any line
from the proton. Fig.~\ref{fig:nlo-nlt} shows
three of the 16 central-cut annihilation diagrams with soft gluon scattering. In diagram (a), the
soft scattering takes place between the hard gluon emission and the photon vertex. To bring the
intermediate quark back on shell after the hard emission, the soft gluon must carry $k^+ \sim
\vec{\ell}_\perp \cdot \vec{k}_\perp/\ell^-$, i.e., a momentum fraction larger by a factor of
order $\ell_\perp/k_\perp \gg 1$, where the gluon distribution is small. When the soft scatterings in the
amplitude and complex conjugate sit on opposite sides of the hard vertex, both soft gluons are
confined to the nucleon of the hard process and there is no length enhancement. Only when the soft scattering happens entirely before the hard process, as
in diagram (b), does one get both the length enhancement and small $x_k$.

Applying this criterion to all 128 central-cut diagrams with soft gluon or soft quark scattering
leaves 24 leading diagrams~\cite{Datta:2026dqr}. Twelve are regular annihilation and Compton
diagrams with soft gluon pre-scattering; the other twelve involve soft quark scattering (gluon
annihilation, Compton-like and all-fermion processes). For the annihilation
diagrams with soft gluon scattering, the sum of the leading terms is
\begin{align}
  \sum |\mathcal{M}|^2 = \!\int &dx_A d^2p_{1\perp} dx_B d^2p_{2\perp} d^2k_\perp dy\, d^2\ell_\perp\!
  \delta\Big(x_A + x_k - \tfrac{q^+}{p_A^+} - \tfrac{\ell_\perp^2}{2y p_A^+ x_B p_B^-}\Big) C(p_\alpha, p_\beta)
  \nonumber\\
  &\times \delta\Big(x_B(1-y) - \tfrac{q^-}{p_B^-}\Big)
  \delta^2(\vec{p}_{1\perp} + \vec{p}_{2\perp} + \vec{k}_\perp - \vec{q}_\perp - \vec{\ell}_\perp)
  \frac{1024\pi^6 (N_C^2-1)\alpha_{EM}^2 f_q^2 \alpha_S^2 R^-}{3Q^2 N_C^3\, x_B p_B^-} \nonumber\\
  &\times \left[ \frac{1 + (1-y)^2}{y\, \ell_\perp^2} + \frac{\ell_\perp^2 - 2y\hat{s}}{y\,(y\hat{s})^2} \right]
  f_A(x_A, p_{1\perp}) f_B(x_B, p_{2\perp}) G_A(x_k, k_\perp) ,
  \label{eq:nlo-nlt}
\end{align}
with $\hat{s} = 2x_A p_A^+ x_B p_B^-$ and $\ell^- = y p_2^-$. Apart from the factor
$R^- C\, G_A(x_k, k_\perp)/p_2^-$ and the extra $\vec{k}_\perp$ in the $\delta$-function, the hard
part is that of NLO annihilation at leading twist. Each of the other channels, including the
exotic ones, reduces in the same way to a leading twist annihilation or Compton hard part with
different parton distributions; as at LO, left and right cut diagrams require normalized TMDs.

\section{Results}

\begin{figure}[t]
  \centering
  \includegraphics[height=0.41\textwidth]{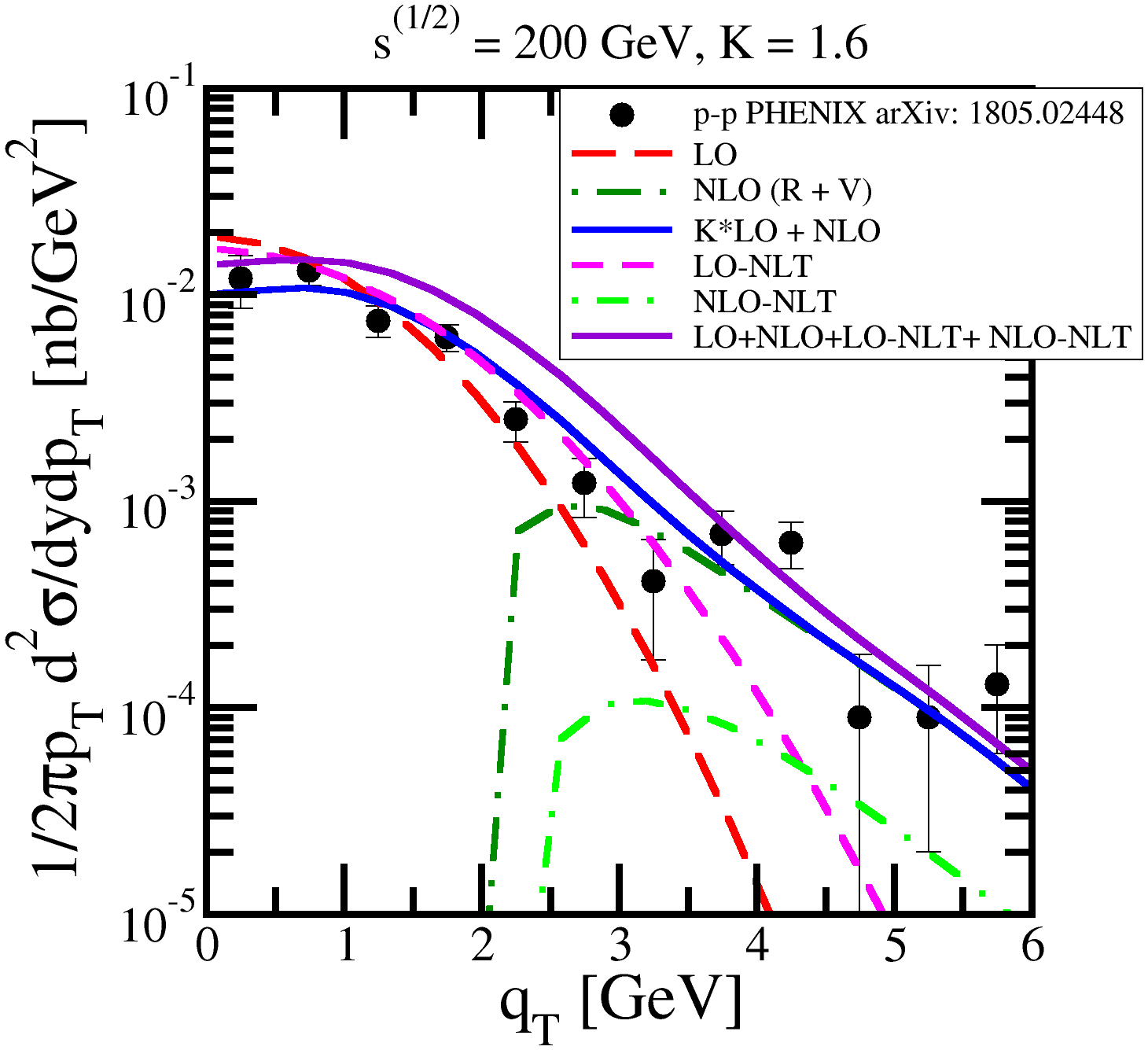}\hspace{0.04\textwidth}
  \includegraphics[height=0.41\textwidth]{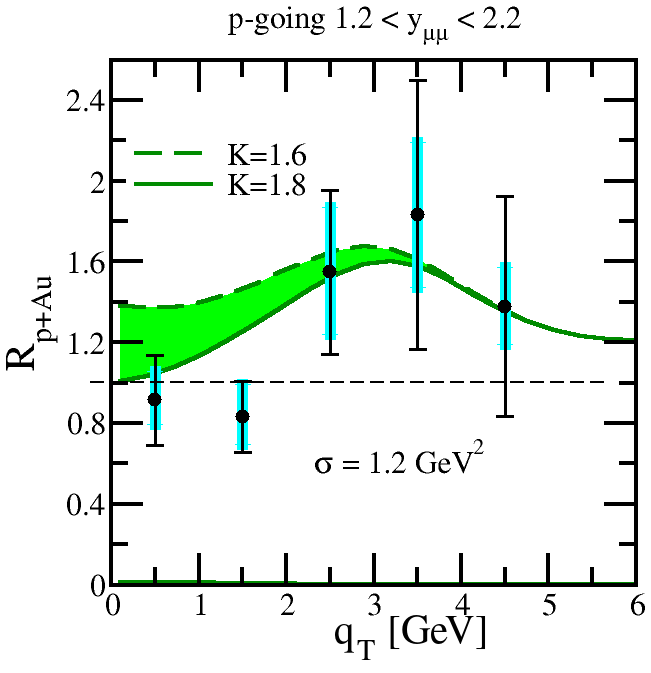}
  \caption{Left: Drell-Yan $q_\perp$ spectrum at $\sqrt{s} = 200$~GeV for $4.8 < Q < 8.2$~GeV,
  compared with PHENIX $p$-$p$ data~\cite{PHENIX:2018dwt}: LO (scaled by $K=1.6$), NLO (real
  plus virtual), their sum, the LO-NLT and NLO-NLT terms, and the sum of all terms. Right: $A$-scaled ratio $R_{p\text{+Au}}$ in the $p$-going direction, $1.2 < y_{\mu\mu}
  < 2.2$, for $\sigma = 1.2~{\rm GeV}^2$, compared with PHENIX data~\cite{PHENIX:2018dwt}; the
  band spans $K = 1.6$ to $1.8$.}
  \label{fig:results}
\end{figure}

Figure~\ref{fig:results} shows our results for $\sigma = 1.2~{\rm GeV}^2$ in Eq.~\eqref{eq:gauss},
as suggested by the PHENIX data, with the LO term scaled by a $K$-factor. The second unitarity
correction, from the virtual diagrams, removes the low-$q_\perp$ divergence of the real NLO and
NLO-NLT terms; following Ref.~\cite{Field:1989uq}, it is included as Gaussians of width $2\sigma$
(NLO) and $3\sigma$ (NLT) that cancel the real-term integrals~\cite{Datta:2026dqr}.

In $p$-$p$ collisions (left panel), the LO term dominates below $q_\perp \approx 2$~GeV and the
NLO term, with its power law tail, at larger $q_\perp$; $K\cdot{\rm LO} + {\rm NLO}$ describes
the PHENIX spectrum. Of the NLT terms, shown for comparison, the LO-NLT contribution is not small,
while the NLO-NLT contribution is a small fraction of the NLO term at large $q_\perp$.

In $p$+Au collisions (right panel), the wider NLT terms move strength from small to
intermediate $q_\perp$. The ratio rises to a maximum of about 1.6 near $q_\perp \approx 3$~GeV and then decreases
slowly towards larger $q_\perp$, reproducing the bump structure seen in the data. At small
$q_\perp$ the calculation is only approximate, as it lacks the resummed collinear (Sudakov) terms
that dominate as $q_\perp \to 0$, and it lies above the data; it becomes exact at large $q_\perp$. When the small-$q_\perp$ region is instead described by
resummed nuclear TMD distributions~\cite{Alrashed:2021csd} and matched to the high-$q_\perp$
calculation, the ratio stays below unity for $q_\perp \lesssim 1.5$~GeV and then rises above
unity~\cite{Datta:2026dqr}.

\section{Summary and outlook}

We have isolated the 24 leading nuclear-enhanced NLT contributions to DY at NLO, in which a
single soft pre-scattering is far removed from the hard process. They involve only forward TMD
distributions, half of them are new flavor-changing contributions, and with Gaussian transverse
momentum distributions they reproduce the bump measured by PHENIX in $p$+Au collisions.
As the approach relies on small $x_k$, the numerical study is restricted to RHIC energy. Extensions to lower-energy fixed-target data~\cite{NA10:1987hho,Alde:1990im,NuSea:1999egr}
and to the LHC are in progress. Including the subleading diagrams, which involve off-forward
distributions and energy loss, may yield more detail in the region of intermediate $q_\perp$. These will be included in a future effort.

\acknowledgments
This work was supported in part by the U.S. Department of Energy (DOE) under grant numbers
DE-SC0013460, DE-FG02-05ER41367 (C.~S.), DE-SC0021969 (S.~A.~J.), DE-SC0007983 (S.~F.~M.~M.) and
DE-FG02-92ER40713 (J.~A.~R.), and by the National Science Foundation (NSF) under grant number
OAC-2004571 (C.~S., E.~K.), within the framework of the JETSCAPE collaboration. I.~S.
acknowledges support by the Deutsche Forschungsgemeinschaft (DFG, German Research Foundation)
through the CRC-TR 211 `Strong-interaction matter under extreme conditions' -- project number
315477589 -- TRR 211.


\begin{thebibliography}{99}

\bibitem{Cronin:1974zm}
E100 collaboration, \emph{Production of hadrons with large transverse momentum at 200, 300, and
400 GeV}, \emph{Phys. Rev. D} \textbf{11} (1975) 3105.

\bibitem{Soudi:2023epi}
I.~Soudi and A.~Majumder, \emph{Azimuthal anisotropy at high transverse momentum in p-p and p-A
collisions}, \emph{Phys. Lett. B} \textbf{859} (2024) 139105 [2308.14702].

\bibitem{Soudi:2024slz}
I.~Soudi and A.~Majumder, \emph{T-odd parton distribution functions and azimuthal anisotropy at
high transverse momentum in p-p and p-A collisions}, \emph{Phys. Rev. C} \textbf{111} (2025)
024901 [2404.05287].

\bibitem{Drell:1970wh}
S.~D.~Drell and T.-M.~Yan, \emph{Massive Lepton Pair Production in Hadron-Hadron Collisions at
High-Energies}, \emph{Phys. Rev. Lett.} \textbf{25} (1970) 316.

\bibitem{NA10:1987hho}
NA10 collaboration, \emph{Observation of a Nuclear Dependence of the Transverse Momentum
Distribution of Massive Muon Pairs Produced in Hadronic Collisions}, \emph{Phys. Lett. B}
\textbf{193} (1987) 373.

\bibitem{Alde:1990im}
D.~M.~Alde et al., \emph{Nuclear Dependence of Dimuon Production at 800-GeV}, \emph{Phys. Rev.
Lett.} \textbf{64} (1990) 2479.

\bibitem{NuSea:1999egr}
NuSea collaboration, \emph{Parton Energy Loss Limits and Shadowing in Drell-Yan Dimuon
Production}, \emph{Phys. Rev. Lett.} \textbf{83} (1999) 2304 [hep-ex/9906010].

\bibitem{PHENIX:2018dwt}
PHENIX collaboration, \emph{PHENIX measurements of charm, bottom, and Drell-Yan via dimuons in
p+p and p+Au collisions at $\sqrt{s_{NN}} = 200$ GeV}, \emph{PoS} \textbf{HardProbes2018} (2018)
160; PHENIX collaboration, \emph{Measurements of $\mu\mu$ pairs from open heavy flavor and
Drell-Yan in p+p collisions at $\sqrt{s} = 200$ GeV}, \emph{Phys. Rev. D} \textbf{99} (2019)
072003 [1805.02448].

\bibitem{Guo:1997it}
X.~Guo, \emph{Nuclear dependence in Drell-Yan transverse momentum distribution}, \emph{Phys.
Rev. D} \textbf{58} (1998) 036001 [hep-ph/9711453].

\bibitem{Fries:1999jj}
R.~J.~Fries, B.~M\"uller, A.~Sch\"afer and E.~Stein, \emph{Angular dependence of the nuclear
enhancement of Drell-Yan pairs}, \emph{Phys. Rev. Lett.} \textbf{83} (1999) 4261
[hep-ph/9907567].

\bibitem{Fries:2000da}
R.~J.~Fries, A.~Sch\"afer, E.~Stein and B.~M\"uller, \emph{Nuclear enhanced higher twist effects
in the Drell-Yan process}, \emph{Nucl. Phys. B} \textbf{582} (2000) 537 [hep-ph/0002074].

\bibitem{Xing:2011fb}
H.~Xing, Y.~Guo, E.~Wang and X.-N.~Wang, \emph{Parton Energy Loss and Modified Beam Quark
Distribution Functions in Drell-Yan Process in p+A Collisions}, \emph{Nucl. Phys. A}
\textbf{879} (2012) 77 [1110.1903].

\bibitem{Johnson:2006wi}
M.~B.~Johnson, B.~Z.~Kopeliovich, M.~J.~Leitch, P.~L.~McGaughey, J.~M.~Moss, I.~K.~Potashnikova
et al., \emph{Nuclear broadening of transverse momentum in Drell-Yan reactions}, \emph{Phys.
Rev. C} \textbf{75} (2007) 035206 [hep-ph/0606126].

\bibitem{Ke:2024emw}
W.~Ke, J.~Terry and I.~Vitev, \emph{Toward a first-principles description of transverse momentum
dependent Drell-Yan production in proton-nucleus collisions}, \emph{JHEP} \textbf{02} (2025) 102
[2408.10310].

\bibitem{Datta:2026dqr}
R.~Datta, R.~Dolan, E.~Kolbusz, I.~Soudi, C.~Sirimanna, A.~Majumder, S.~A.~Jahan,
S.~F.~M.~Mehdi and J.~A.~Raj, \emph{Drell-Yan production at high transverse momentum in $p$-$A$
at Next-to-Leading Twist}, 2612.16020.

\bibitem{Collins:1984kg}
J.~C.~Collins, D.~E.~Soper and G.~F.~Sterman, \emph{Transverse Momentum Distribution in Drell-Yan
Pair and W and Z Boson Production}, \emph{Nucl. Phys. B} \textbf{250} (1985) 199.

\bibitem{Collins:2011zzd}
J.~Collins, \emph{Foundations of Perturbative QCD}, Cambridge University Press (2011).

\bibitem{Qiu:1990xxa}
J.~Qiu and G.~Sterman, \emph{Power corrections in hadronic scattering. 1. Leading $1/Q^2$
corrections to the Drell-Yan cross-section}, \emph{Nucl. Phys. B} \textbf{353} (1991) 105.

\bibitem{Qiu:1990xy}
J.~Qiu and G.~Sterman, \emph{Power corrections to hadronic scattering. 2. Factorization},
\emph{Nucl. Phys. B} \textbf{353} (1991) 137.

\bibitem{Dulat:2015mca}
S.~Dulat, T.-J.~Hou, J.~Gao, M.~Guzzi, J.~Huston, P.~Nadolsky et al., \emph{New parton
distribution functions from a global analysis of quantum chromodynamics}, \emph{Phys. Rev. D}
\textbf{93} (2016) 033006 [1506.07443].

\bibitem{Eskola:2016oht}
K.~J.~Eskola, P.~Paakkinen, H.~Paukkunen and C.~A.~Salgado, \emph{EPPS16: Nuclear parton
distributions with LHC data}, \emph{Eur. Phys. J. C} \textbf{77} (2017) 163 [1612.05741].

\bibitem{Majumder:2007hx}
A.~Majumder and B.~M\"uller, \emph{Higher twist jet broadening and classical propagation},
\emph{Phys. Rev. C} \textbf{77} (2008) 054903 [0705.1147].

\bibitem{H1:2009pze}
H1 and ZEUS collaborations, \emph{Combined Measurement and QCD Analysis of the Inclusive
$e^\pm p$ Scattering Cross Sections at HERA}, \emph{JHEP} \textbf{01} (2010) 109 [0911.0884].

\bibitem{Field:1989uq}
R.~D.~Field, \emph{Applications of Perturbative QCD}, Frontiers in Physics vol. 77,
Addison-Wesley, Redwood City (1989).

\bibitem{Ellis:1981hk}
R.~K.~Ellis, G.~Martinelli and R.~Petronzio, \emph{Lepton Pair Production at Large Transverse
Momentum in Second Order QCD}, \emph{Nucl. Phys. B} \textbf{211} (1983) 106.

\bibitem{Alrashed:2021csd}
M.~Alrashed, D.~Anderle, Z.-B.~Kang, J.~Terry and H.~Xing, \emph{Three-dimensional imaging in
nuclei}, \emph{Phys. Rev. Lett.} \textbf{129} (2022) 242001 [2107.12401].

\end{thebibliography}
\end{document}